\documentclass[11pt,a4paper]{article}
\usepackage[english]{babel}
\usepackage[utf8]{inputenc}

\usepackage{slashed}
\usepackage{epsf}
\usepackage{cite}
\usepackage{graphicx}
\usepackage{subcaption} 
\usepackage{verbatim} 
\usepackage{amsmath}
\usepackage{amssymb}
\usepackage{mathrsfs}
\usepackage{mathbbol}
\usepackage{amsfonts}
\usepackage{bbding}
\usepackage{array}
\usepackage[
colorlinks=true
,urlcolor=black
,anchorcolor=black
,citecolor=black
,filecolor=black
,linkcolor=black
,menucolor=black
,linktocpage=true
,pdfproducer=medialab
,pdfa=true
]{hyperref}
\usepackage{color} 

\usepackage[left=2cm,right=2cm,top=2cm,bottom=2cm]{geometry}
\usepackage{tikz}
\usetikzlibrary{shapes,arrows,positioning,automata,backgrounds,calc,er,patterns}
\usepackage[compat=1.1.0]{tikz-feynman}

\vspace {1cm}
\allowdisplaybreaks
\usepackage{slashed}

\begin{document}

\begin{center}
\vspace*{1mm}
\vspace{1.3cm}
{\large\bf 
HIGH-ENERGY CLFV SCATTERING AT {$\boldsymbol{\mu}$}TRISTAN: \\
IMPACT OF HEAVY NEUTRAL LEPTONS}

\vspace*{0.6cm}

{
Emanuelle Pinsard        \\
{\em Physik-Institut, Universit\"at Z\"urich, CH-8057 Z\"urich, Switzerland} \\
Jonathan Kriewald        \\
{\em Jožef Stefan Institut, Jamova Cesta 39, P. O. Box 3000,  \\ \em1001 Ljubljana, Slovenia} \\
Ana M. Teixeira        \\
{\em Laboratoire de Physique de Clermont Auvergne (UMR 6533), CNRS/IN2P3,  \\ \em
Univ. Clermont Auvergne, 4 Av. Blaise Pascal, 63178 Aubi\`ere Cedex,
France}
}

\end{center}
\vspace*{0.6cm}

\baselineskip=11.6pt

\begin{abstract}
We investigate the prospects of the proposed asymmetric collider $\mu$TRISTAN to probe charged lepton flavour violating (cLFV) scatterings induced by heavy neutral leptons~\cite{Kriewald:2024cnt}. Within the Inverse Seesaw (3,3), we compare the projected sensitivity of $\mu$TRISTAN with low-energy cLFV searches, and with flavour violating $Z$ decays at FCC-ee. Our results show that $\tau$-flavour violating scatterings can surpass the sensitivity of future high-intensity experiments and Tera-$Z$ facilities over significant regions of the Inverse Seesaw parameter space, highlighting the discovery potential of $\mu$TRISTAN for New Physics.
\end{abstract}
\baselineskip=14pt
\section{Introduction}

Future high-energy lepton colliders will offer unique opportunities to search for physics beyond the Standard Model (SM) through precision measurements and rare processes. Among the proposed facilities, the asymmetric $\mu^+e^-$ collider $\mu$TRISTAN~\cite{Hamada:2022mua,Lu:2020dkx,2210.11083} provides a particularly clean environment to investigate charged lepton flavour violation (cLFV), with negligible SM backgrounds and access to numerous flavour-changing scattering channels.

Heavy neutral leptons (HNL), introduced in SM extensions to account for neutrino masses and mixings, can naturally induce cLFV interactions. In particular, they generate $\mu^+e^- \to \ell_\alpha^+ \ell_\beta^-$ scatterings at $\mu$TRISTAN, whose loop topologies are related to those of low-energy cLFV decays and flavour violating $Z$ decays. These connections allow for a direct comparison between collider searches and high-intensity experiments.

We have studied the potential of $\mu$TRISTAN to probe heavy neutral leptons through cLFV scatterings. We first illustrate the general features of the signal in a minimal ``3+2'' extension of the SM before considering the Inverse Seesaw (ISS)~\cite{Schechter:1980gr,Gronau:1984ct,Mohapatra:1986bd}, a well-motivated low-scale mechanism for neutrino mass generation. We then compare the projected sensitivity of $\mu$TRISTAN with that of current and future low-energy and $Z$-pole searches, showing that $\tau$-flavour violating scatterings provide particularly powerful and complementary probes of the ISS parameter space.

\section{Charged lepton flavour violation at $\boldsymbol{\mu}$TRISTAN}

The proposed asymmetric $\mu^+e^-$ collider $\mu$TRISTAN offers a unique laboratory for high-energy cLFV searches. Compared to conventional lepton colliders, its asymmetric beam configuration provides a particularly clean environment in which many flavour violating processes are free from SM backgrounds. The proposed operating energies
$$\sqrt{s}=\{126.5,\,346.4,\,447.2,\,1095.4\}\:\mathrm{GeV}\,,$$
together with an expected integrated luminosity of up to $1~\mathrm{ab}^{-1}$ in 10 years of data-taking, render $\mu$TRISTAN a very promising facility to probe New Physics through rare scattering processes.

\begin{figure}
    \centering
    \includegraphics[width=0.8\linewidth]{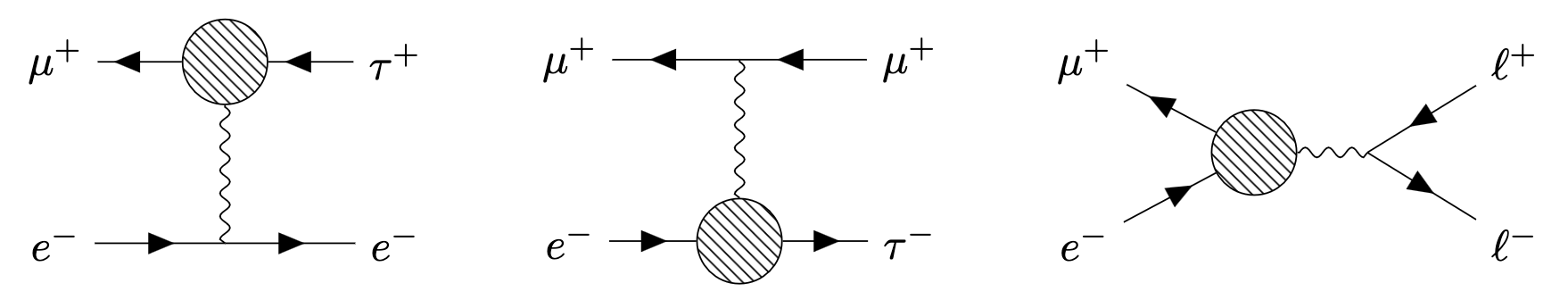} \\ \vspace{2mm}\includegraphics[width=0.98\linewidth]{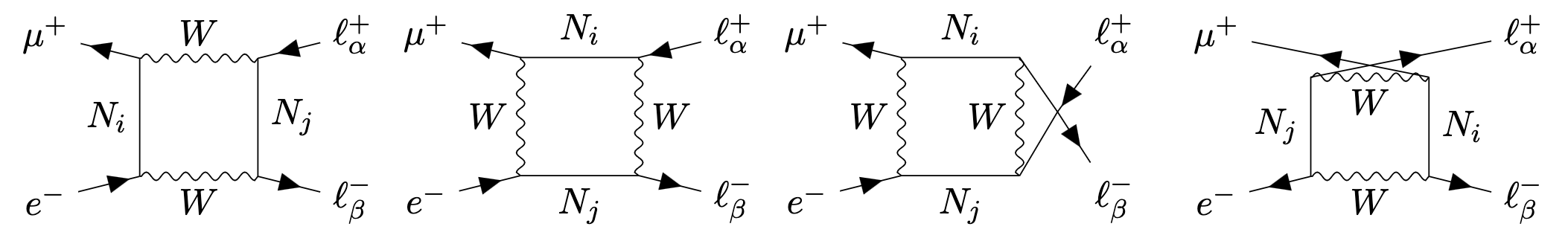}
    \caption{\textit{Upper row: Feynman diagrams contributing to $\mu^+e^-\to \tau^+e^-$, $\mu^+e^-\to \mu^+\tau^-$ and $\mu^+e^-\to \ell^+\ell^-$. The shaded ``blob" denotes the inclusion of one-loop triangle diagrams (with the associated charged-lepton leg corrections). Lower row: box diagrams contributing to $\mu^+ e^-\to \ell^+_\alpha \ell^-_\beta$.}}
    \label{fig:diag}
\end{figure}

The cLFV scatterings $\mu^+e^- \to \ell_\alpha^+ \ell_\beta^-$ are generated by the one-loop penguin and box diagrams shown in Fig.~\ref{fig:diag}. Penguin diagrams mediate the $t$-channel processes $\mu^+e^-\to\tau^+e^-$ and $\mu^+e^-\to\mu^+\tau^-$, with the flavour transition occurring respectively on the muon and electron lines. They also contribute to the $s$-channel processes leading to same-flavour final states, $\mu^+e^-\to\ell^+\ell^-$. Box diagrams contribute to all channels, while the doubly flavour violating process $\mu^+e^-\to e^+\mu^-$ is generated exclusively through box diagrams.

Interestingly, these topologies are closely related to other cLFV observables, including radiative and three-body lepton decays, muonium oscillations, $\mu-e$ conversion in nuclei, and $Z \to \ell_\alpha \ell_\beta$ decays. This enables a direct comparison with complementary low-energy and electroweak precision probes.

\section{Heavy neutral lepton scenarios}

Heavy neutral leptons are one of the simplest and well-motivated extensions of the SM to explain neutrino masses and mixings. If their mixing with the active neutrinos is sizeable, they can induce significant contributions to cLFV observables, including the scattering channels considered here. 

To illustrate the general features of cLFV scattering at $\mu$TRISTAN, we first study a minimal ``3+2'' extension, in which two heavy Majorana sterile states are added to the SM. This ad-hoc construction provides a simple model-independent framework to investigate the dependence of the scattering cross-sections on the heavy neutrino masses.

We subsequently consider the Inverse Seesaw (3,3) realisation, extending the SM via three generations of right-handed neutrinos and three additional sterile fermions. In this low-scale seesaw model, the light neutrino masses are 
\begin{equation}
m_\nu \simeq
m_D\left(M_R^{-1}\right)^T
\mu_X
M_R^{-1}
m_D^T,
\end{equation}
in which the small lepton number violating (LNV) parameter $\mu_X$ naturally suppresses the active neutrino masses, allowing the heavy neutrinos to lie at the TeV scale with sizeable active-sterile mixings. 

To reproduce neutrino oscillation data and efficiently explore the ISS parameter space we rely on a modified Casas-Ibarra~\cite{Casas:2001sr} parametrisation, fixing the light neutrino parameters to the NuFit~6.0 best-fit values for normal ordering.

Throughout the analysis, we impose all relevant theoretical and experimental constraints, including perturbative unitarity, bounds on leptonic non-unitarity, electroweak precision observables, lepton flavour universality tests, and current limits from cLFV searches.

\section{Results}

We first illustrate the behaviour of the cLFV scattering cross-sections in the minimal ``3+2'' framework, before analysing the ISS(3,3) and comparing the reach of $\mu$TRISTAN with that of low-energy and $Z$-pole observables.

\begin{figure}[h!]
    \centering
    \mbox{\includegraphics[width=0.48\linewidth]{ 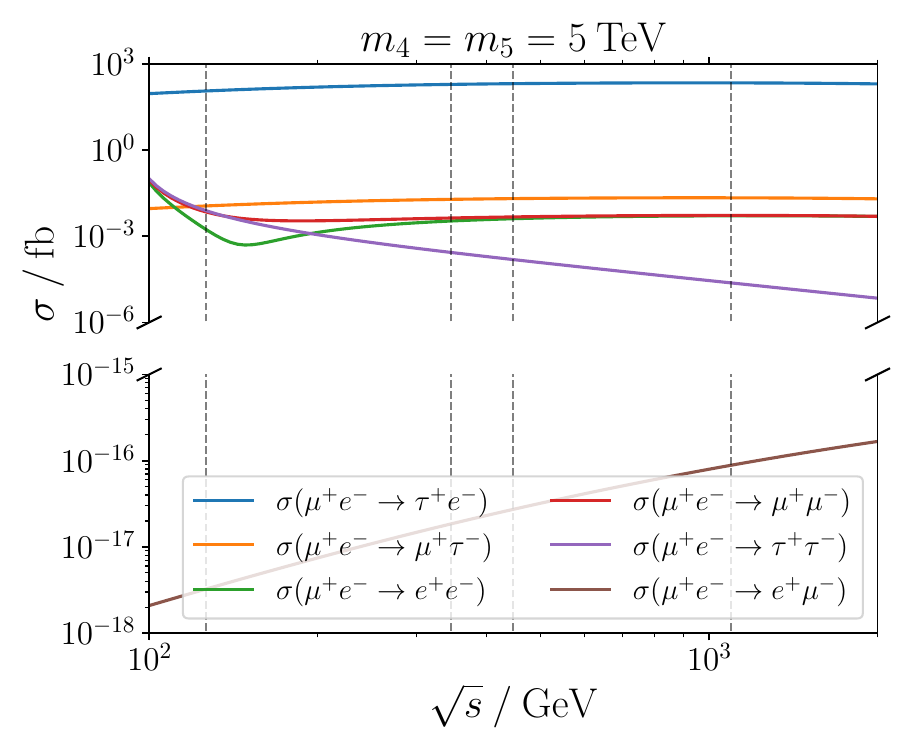}
    }
    \caption{\textit{Behaviour of the different cross-sections $\mu^+ e^- \to \ell_\alpha^+ \ell_\beta^-$ with respect to $\sqrt{s}$, for $m_4 = m_5 = 5$ TeV. The dashed vertical lines denote the proposed centre-of-mass energies $\sqrt{s}\in \{126.5, 346.4, 447.2, 1095.4\}\:\mathrm{GeV}$.
    }}
    \label{fig:baby3p2_vs_s}
\end{figure}

Figure~\ref{fig:baby3p2_vs_s} shows the dependence of the various cLFV scattering cross-sections on the centre-of-mass energy for a representative benchmark of the ``3+2'' construction. The $t$-channel dominated processes, $\mu^+e^-\to\tau^+e^-$ and $\mu^+e^-\to\mu^+\tau^-$, are nearly independent of $\sqrt{s}$ over the explored range. In contrast, flavour-conserving final states receive both $s$- and $t$-channel contributions, resulting in sizeable interference effects at intermediate energies before the $t$-channel becomes dominant. The $\tau^+\tau^-$ channel remains largely driven by $s$-channel contributions, whereas the doubly flavour violating process $\mu^+e^-\to e^+\mu^-$, generated exclusively by box diagrams, is strongly suppressed. 
These results suggest that the $\tau$-flavour violating channels are the most promising signatures induced by HNL at an asymmetric $\mu^+e^-$ collider.

\begin{figure}[h!]
    \centering
    \mbox{\includegraphics[width=0.48\linewidth]{ 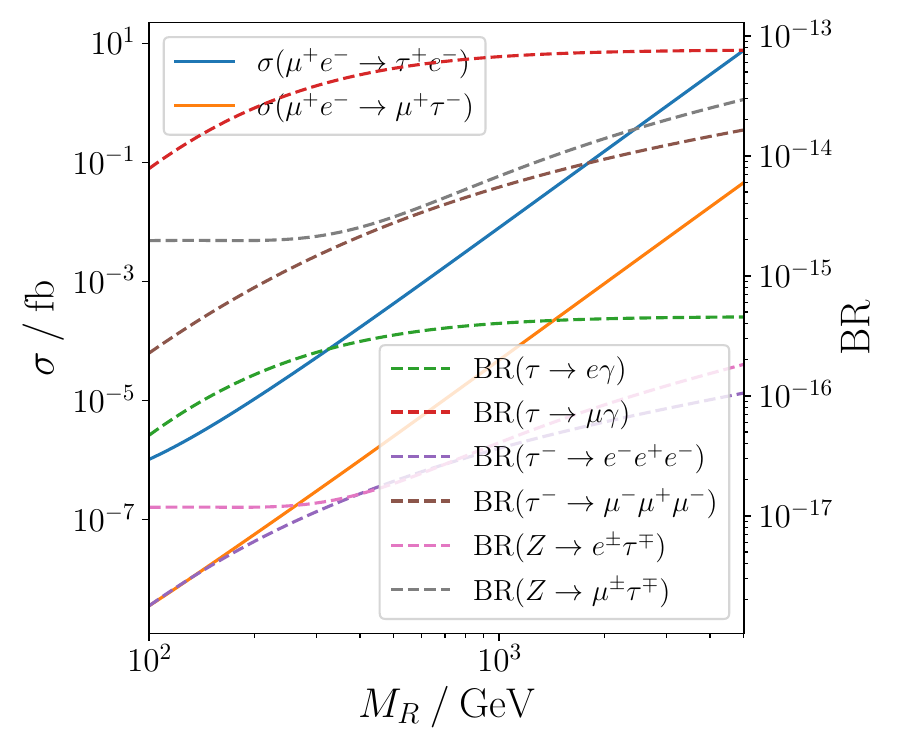}\includegraphics[width=0.48\linewidth]{ 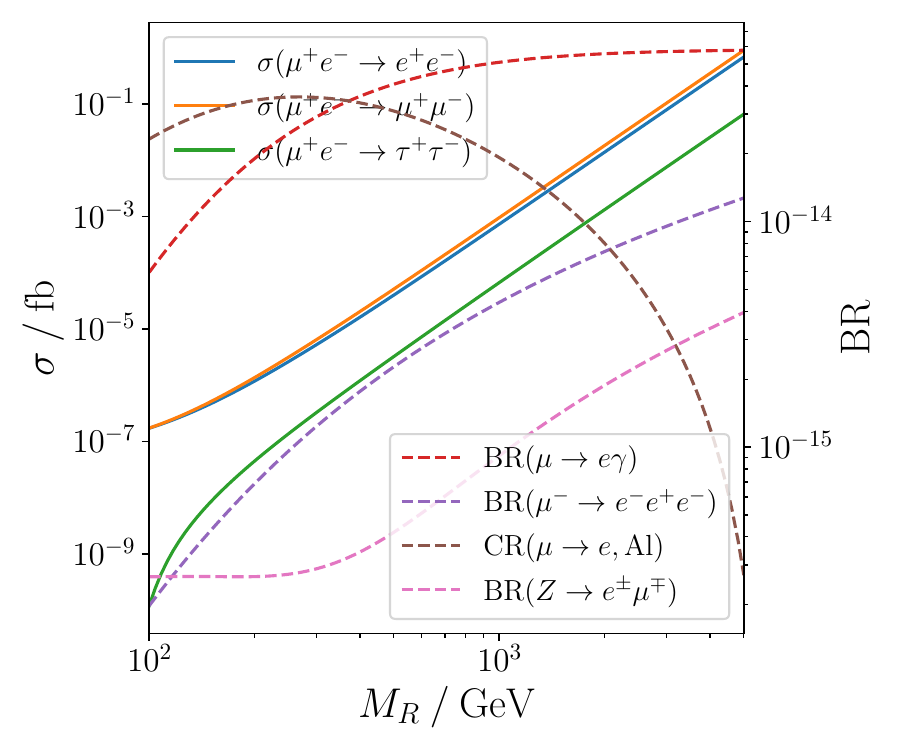}}
    \caption{\textit{Comparative prospects for $\sigma(\mu^+ e^- \to \ell_\alpha^+ \ell_\beta^-)$ as a function of the degenerate $M_R$ masses, for $\mu_X = 10^{-6}\:\mathrm{GeV}$ and $\sqrt s=346.4$~GeV. On the secondary $y$-axes we display the rates for associated cLFV processes: radiative and 3-body decays, $\mu-e$ conversion and cLFV $Z$ boson decays.}}
    \label{fig:ISS_CI_cLFV}
\end{figure}

We next consider the ISS(3,3), setting the heavy mass $M_R$ to be diagonal and universal. We compare in Fig.~\ref{fig:ISS_CI_cLFV} the cross-sections at $\mu$TRISTAN with the relevant low-energy and $Z$-pole cLFV branching fractions. 

While low-energy experiments remain the most sensitive tests of $\mu-e$ flavour violation (see right panel), the situation is remarkably different for channels involving $\tau$ leptons (displayed in the left panel). 
In the ISS(3,3), the corresponding rare leptonic and $Z$ decays clearly lie below the projected future experimental sensitivities, whereas the scattering processes $\mu^+e^-\to\tau^+e^-$ and $\mu^+e^-\to\mu^+\tau^-$ can yield hundreds to thousands of events for an integrated luminosity of $1~\mathrm{ab}^{-1}$. 
Therefore, $\mu$TRISTAN would provide a unique probe of $\tau$ flavour violation, extending the reach of both future low-energy experiments and FCC-ee~\cite{FCC:2025lpp}, and potentially discovering the ISS(3,3) via $\tau$-cLFV scattering.

\begin{figure}
    \centering
    \includegraphics[width=0.65\linewidth]{ 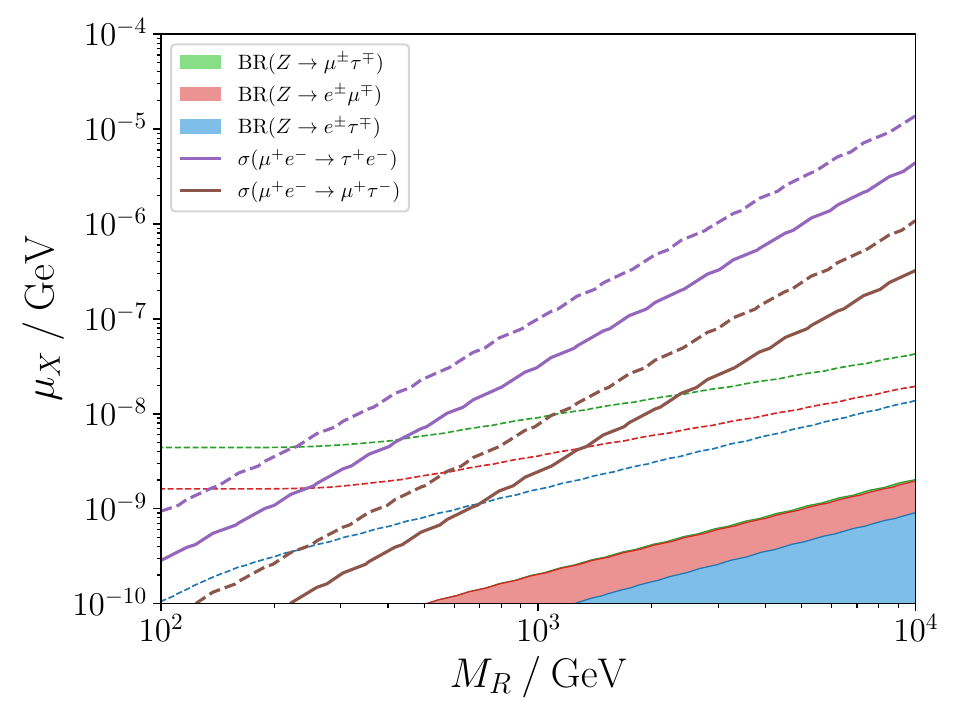}
    \caption{\textit{Prospects for ISS(3,3) cLFV searches depicted in the $(M_R-\mu_X)$ plane:
    current bounds (shaded regions) and future sensitivity (dashed lines) of cLFV $Z$ decays, together with the projected sensitivity of $\mu$TRISTAN searches for $\mu^+e^-\to\tau^+e^-$ and $\mu^+e^-\to\mu^+\tau^-$ scatterings. 
    For the cross-sections, solid (dashed) lines correspond to $100\:\mathrm{ fb}^{-1}$ luminosity ($1\:\mathrm{ ab}^{-1}$).}
    }
    \label{fig:contour_CI_Z}
\end{figure}

Motivated by these significant event rates, we estimated the potential of $\mu$TRISTAN in constraining the ISS(3,3) parameter space spanned by the HNL scale $M_R$ and the size of the LNV parameter, $\mu_X$. 
Assuming an integrated luminosity of $100~\mathrm{fb}^{-1}$ (and $1~\mathrm{ab}^{-1}$), a conservative total signal efficiency of $1\%$, and requiring at least ten signal events (corresponding to a total significance of $3\,\sigma$) we obtained the projected sensitivities shown in Fig.~\ref{fig:contour_CI_Z}. 
These prospects are compared with the current limits and future FCC-ee reach for cLFV $Z$ decays. The $\mu$TRISTAN sensitivity extends well beyond that of a future Tera-$Z$ factory over an important part of the $(M_R,\mu_X)$ parameter space, particularly towards larger values of the LNV parameter $\mu_X$. 
Searches for the $\tau$-flavour violating channels $\mu^+e^-\to\tau^+e^-$ and $\mu^+e^-\to\mu^+\tau^-$ therefore constitute a very promising avenue to discover HNL at a future asymmetric lepton collider.

\section{Conclusions}

We have investigated the prospects for cLFV scatterings at the proposed asymmetric $\mu^+e^-$ collider $\mu$TRISTAN in the presence of HNL. Using a minimal ``3+2'' framework, we first characterised the behaviour of the different scattering channels before studying the phenomenologically well-motivated ISS(3,3) mechanism for neutrino mass generation.

Our results indicate that $\mu$TRISTAN is particularly sensitive to cLFV processes involving $\tau$ leptons. While low-energy searches remain the most powerful probes of $\mu-e$ flavour violation, the processes $\mu^+e^-\to\tau^+e^-$ and $\mu^+e^-\to\mu^+\tau^-$ can significantly outperform future low-energy searches and flavour violating $Z$ decays at FCC-ee across significant regions of the ISS parameter space.

These findings demonstrate the strong complementarity of high-energy scattering at $\mu$TRISTAN and other cLFV facilities, establishing high-energy $\tau$-flavour violating scattering as one of the most promising signatures of HNL at future lepton colliders.

\end{document}